\documentclass[%
 reprint, 
superscriptaddress,
preprintnumbers,
 amsmath,amssymb,
aps, 
prl,
]{revtex4-2}

\usepackage{graphicx}% Include figure files
\usepackage{dcolumn}% Align table columns on decimal point
\usepackage{bm}% bold math
\usepackage{hyperref}% add hypertext capabilities
\usepackage{color}
\usepackage{xcolor}
\usepackage{cancel}
\usepackage{ulem}
\definecolor{wyamada}{RGB}{70,130,180}

\begin{document}

%\preprint{APS/123-QED}
\preprint{RIKEN-iTHEMS-Report-26, FQSP-26-4, YITP-26-205}

\title{\textbf{Charmonia Scattering from Lattice QCD} 
}% 

%========================================================================
\author{Yan Lyu}
\email{ylyu@g.ecc.u-tokyo.ac.jp}
\affiliation{RIKEN Center for Interdisciplinary Theoretical and
Mathematical Sciences (iTHEMS), RIKEN, Wako 351-0198, Japan}
\affiliation{Graduate School of Science, The University of Tokyo, Bunkyo-ku, Tokyo 113-0033, Japan}

\author{Sinya Aoki}
\email{saoki@yukawa.kyoto-u.ac.jp}
\affiliation{Fundamental Quantum Science Program (FQSP), TRIP Headquarters, RIKEN, Wako 351-0198, Japan}
\affiliation{Center for Gravitational Physics and Quantum Information, Yukawa Institute for Theoretical Physics, Kyoto University, Kyoto 606-8502, Japan}

\author{Takumi Doi}
\email{doi@ribf.riken.jp}
\affiliation{RIKEN Center for Interdisciplinary Theoretical and
Mathematical Sciences (iTHEMS), RIKEN, Wako 351-0198, Japan}

\author{Tetsuo Hatsuda}
\email{thatsuda@riken.jp}
\affiliation{RIKEN Center for Interdisciplinary Theoretical and
Mathematical Sciences (iTHEMS), RIKEN, Wako 351-0198, Japan}
\affiliation{Kavli Institute for the Physics and Mathematics of the Universe (Kavli IPMU), WPI, The University of Tokyo, Kashiwa, Chiba 277-8568, Japan}

\author{Wren Yamada}
\email{rento.yamada@riken.jp}
\affiliation{RIKEN Center for Interdisciplinary Theoretical and
Mathematical Sciences (iTHEMS), RIKEN, Wako 351-0198, Japan}
%========================================================

\date{\today}% It is always \today, today,
             %  but any date may be explicitly specified

\begin{abstract}
The interactions between two charmonia are studied using $(2+1)$-flavor lattice QCD simulations at the physical pion mass. The coupled $\eta_c\eta_c$--$J/\psi J/\psi$ potentials in the $S$ wave with total spin $J=0$ are extracted using the HAL QCD method and analyzed to explore their connections to heavy-quark spin symmetry and the two-pion-exchange mechanism. The coupled-channel scattering analysis reveals a pair of complex-conjugate resonance poles of the quasivirtual type  near the $J/\psi J/\psi$ threshold, which significantly contributes to scattering observables in this region.
Near-threshold $J/\psi J/\psi$ scattering with total spin $J=2$ and its connection to heavy-quark spin symmetry are also discussed.
\end{abstract}

%\keywords{Suggested keywords}%Use showkeys class option if keyword
                              %display desired
\maketitle

%\tableofcontents

{\it Introduction.}--
One of the central questions in low-energy nonperturbative QCD is how quarks and gluons assemble into hadrons beyond conventional quark-model structures. A particularly intriguing example is the fully charmed sector, where several resonance-like structures have recently been observed in the $J/\psi J/\psi$ spectrum between about $6.6$ and $7.1$ GeV at the LHC~\cite{LHCb:2020bwg,ATLAS:2023bft,CMS:2023owd,CMS:2025fpt}.

On the theoretical side, extensive phenomenological studies have been devoted to interpreting these observations using various models of charmonium interactions~\cite{Chao:2020dml,Dong:2020nwy,Dong:2021lkh,Wang:2021kfv,Meng:2024yhu,Ma:2024vsi,Wang:2025hex,Liu:2025nze,Zhang:2026hau}, some of which also predict additional states near the $J/\psi J/\psi$ threshold around $6.2$ GeV~\cite{Dong:2020nwy,Dong:2021lkh}.
Beyond their phenomenological relevance, charmonium interactions also offer a unique opportunity to explore heavy-quark spin symmetry (HQSS) and the interplay between heavy quarks and dynamic light quarks~\cite{Manohar:2000dt,Bodwin:1994jh,Brambilla:2010cs}. 
In particular, the interaction from multiple gluons exchanges between two compact charmonia 
are expected to manifest through two-pion exchange (TPE) at long distances~\cite{Fujii:1999xn,Brambilla:2015rqa,Hatsuda:2026bkb, Bhanot:1979vb, Lyu_Nphi_PRD2022,Lyu:2024ttm}.
It is therefore desirable to determine charmonium interactions directly from first-principles QCD.
Recent lattice QCD studies have made progress toward determining these interactions from first principles~\cite{Meng:2024czd,Li:2025vbd,Li:2025ftn}, but have so far been limited to heavy pion masses and neglected coupling to nearby channels.

The purpose of this Letter is to present a lattice QCD study of charmonium interactions at the physical pion mass, incorporating the coupled $\eta_c\eta_c$--$J/\psi J/\psi$ channels.
Using the extracted potentials, we examine the interactions in light of HQSS and long-range TPE dynamics, and further investigate near-threshold scattering to explore the possible emergence of poles from the interactions.

{\it Coupled-channel HAL QCD method.}--
To extract coupled-channel interactions, we start with an equal-time Nambu-Bethe-Salpeter (NBS) wavefunction~\cite{Ishii2007, Aoki2020}, defined in a finite spatial volume $V$ as
\begin{align}
    \varphi^{n}_{\alpha\beta}(\vec r)=\frac{e^{E_nt}}{Z_\alpha V}\sum_{\vec x}\langle 0|\phi_\alpha(\vec x+\vec r,t)\phi_\alpha(\vec x, t)|E_n,2\phi_\beta\rangle_{\mathrm{in}},
\end{align}
where the channel index $\alpha,\beta=0,1$ denotes the $\eta_c\eta_c$ and $J/\psi J/\psi$ channels, hereafter referred to as $2\eta_c$ and $2J/\psi$, respectively, in $S$ wave with total spin zero at the energy of $E_n$.
The wavefunction renormalization factor is determined from the single-particle state at rest as,  $Z^{1/2}_\alpha=\langle0|\phi_\alpha(\vec 0,0)|\phi_\alpha,\vec p=0\rangle$.
The NBS wavefunction $\varphi^{n}_{\alpha\beta}(\vec r)$ encodes the $S$ matrix via its asymptotic behavior, and allows for extracting faithful coupled-channel interactions
~\cite{Ishii2007,Aoki:2011gt,Aoki:2012bb} through its deviation from the corresponding free wave,
$\left(\frac{(k^n_\alpha)^2}{m_\alpha} +\frac{\nabla^2}{m_\alpha} \right)\varphi^n_{\alpha\beta}(\vec r)=\sum\limits_{\gamma}\int d^3\vec r' U_{\alpha\gamma}(\vec r,\vec r')\varphi^n_{\gamma\beta}(\vec r')$,
where the channel momentum satisfies $E^2_n/4=m_\alpha^2 + (k^n_\alpha)^2$.

Since the potential kernel $U$ is energy independent, it is advantageous to extract it from a superposition of NBS wavefunctions with different energies~\cite{Ishii2012}, thereby avoiding the need for individual-state isolation.
To this end, we define the $R$ correlator as,
\begin{align}
    & R_{\alpha\beta}(\vec r,t)=\sum_{\vec x}\frac{\langle0| \phi_\alpha(\vec x+ \vec r,t)\phi_\alpha(\vec x,t)\overline{\mathcal{J}}_\beta(0)|0\rangle_c}{Z_\alpha V e^{-2m_\alpha t}} \nonumber \\ 
    &=\sum_{n,\gamma}A_{\gamma\beta}^n \varphi^n_{\alpha\gamma}(\vec r)e^{-(E_n-2m_\alpha)t}+O(e^{-(E_\mathrm{inel}-2m_\alpha)t}),\label{Eq_R}
\end{align}
where the subscript $c$ means its connected part and the overlap factor of the source operator $\mathcal{J}_\beta$ is given by $A_{\gamma\beta}^n=\langle E_n,2\phi_\gamma|\overline{\mathcal{J} }_\beta(0)|0\rangle$.
Contributions from inelastic channels higher than $\alpha,\beta$ channels are exponentially suppressed at large Euclidean time $t$ as $O(e^{-(E_{\mathrm{inel}}-2m_\alpha)t})$, where $E_{\mathrm{inel}}$ denotes the threshold of inelastic channels. 
The relevant higher two-body channels involve narrow excited charmonium resonances such as $\eta_c(2S)$ and $\psi(2S)$.
We neglect higher four-body channels such as $\eta_c\eta_c\pi\pi$ and $J/\psi J/\psi\pi\pi$, whose contributions are expected to be suppressed by the limited phase space  and the small overlap with our two-charmonium operators.
Vacuum contribution is understood as subtracted.
The $R$ correlator then satisfies the following time-dependent coupled-channel equation~\cite{Ishii2012},
\begin{align}
& \left(\frac{1}{4m_\alpha}\frac{\partial^2}{\partial t^2}-\partial_t+\frac{\nabla^2}{m_\alpha} \right) R_{\alpha\beta}(\vec r,t) \nonumber \\
=& \sum_{\gamma}\int d^3\vec r' U_{\alpha\gamma}(\vec r,\vec r')R_{\gamma\beta}(\vec r',t) e^{2(m_\alpha-m_\gamma)t}.
\end{align}
At low energies, the nonlocal potential kernel can be systematically expanded in spatial derivatives. At leading order (LO), this derivative expansion yields a local potential, $U_{\alpha\beta}(\vec r,\vec r')=(V_{\alpha\beta}(\vec r)+O(\nabla^2))\delta(\vec r-\vec r')$.

\if 1==0
Although the QCD eigenstates $|E_n,2\phi_\beta\rangle_{\mathrm{in}}$ are mutually orthogonal, 
the corresponding NBS wavefunctions $\varphi^n_{\alpha\beta}(\vec r)$ are not necessarily so. Consequently, the potential kernel $U_{\alpha\beta}(\vec r,\vec r')$, and hence its LO approximation $V_{\alpha\beta}(\vec r)$, is in general non-Hermitian.
Nevertheless, the non-Hermitian Hamiltonian
$H=H_0-\Delta_{\mathrm{thr}}+V$,%\label{Eq_H_org}
with
$H_0=\mathrm{diag}\left(-\frac{\nabla^2}{m_0},-\frac{\nabla^2}{m_1}\right)$ and $\Delta_\mathrm{thr}=\mathrm{diag}(0, 2(m_0-m_1))$
can be transformed into an equivalent Hermitian Hamiltonian $\widetilde H$ through a similarity transformation, as long as its eigenvalues are real.
Writing the eigen-decomposition of $H$ as, $HX=X\Lambda_E$,
where $\Lambda_E$ is a real diagonal matrix and the columns of $X$ are the right eigenvectors, the similarity transformation $\rho$ can be constructed as, $\rho^2=(X^{-1})^\dagger X^{-1}$.
This transformation preserves the eigenvalues and gives
\begin{align}
\widetilde H
&=\rho H\rho^{-1}
=H_0-\Delta_{\mathrm{thr}}+\widetilde U,\label{Eq_H_tilde}\\
\widetilde U
&=\rho V\rho^{-1}
-[H_0-\Delta_\mathrm{thr},\rho]\rho^{-1}. \label{Eq_U_tilde}
\end{align}
By construction, $\widetilde H$ and the resulting potential $\widetilde U$ are Hermitian.
\fi

{\it Numerical setup.}--
We use $(2+1)$-flavor QCD configurations at the physical point,``HAL-conf-2023", with $m_\pi\simeq137$ MeV, generated on a large lattice volume of $L=96$ ($La\simeq8.1$ fm)~\cite{Aoyama:2024cko}. 
The charm quark is described by the relativistic heavy-quark (RHQ) action~\cite{Aoki2003,Namekawa2017}. 
Two sets of RHQ parameters are employed to interpolate to the physical charm-quark mass~\cite{ParticleDataGroup:2026mpi}, yielding $m_{J/\psi}=3093.5(1)$ MeV and $m_{\eta_c}=2994.3(1)$ MeV~\cite{Supp}.

We use local operators at the sink~\cite{Supp} and Coulomb-gauge-fixed wall sources to enhance the overlap with near-threshold states~\cite{Lyu:2022tsd,Lyu:2025lnd,Lyu:2025ncq}.
In calculating the correlation functions, we include both direct and quark-rearrangement Wick contractions while neglecting annihilation and box-type contractions, following previous studies~\cite{Meng:2024czd,Li:2025ftn,Li:2025vbd}.
The annihilation contribution is doubly OZI suppressed.
The box-type contribution is dominated at large Euclidean times by single-charmonium states lying well below the two-charmonium thresholds~\cite{Li:2025vbd}. 
We neglect this contribution assuming that these states couple weakly to the two-charmonium systems considered here.
Since our analysis focuses on scattering near the $2J/\psi$ and $2\eta_c$ thresholds, the omitted contributions are expected to have only minor effects on our results.

Measurements are performed on 320 gauge configurations, with 32 calculations on each configuration to improve the statistics. The calculations are carried out using the code sets of Refs.~\cite{Doi2013,Ishikawa2023,bridge}, with periodic boundary conditions in all four directions.
The jackknife method with a bin size of 20 configurations is used for statistical analysis.

\begin{figure}[htbp]
    \centering
    \includegraphics[width=1.0\linewidth]{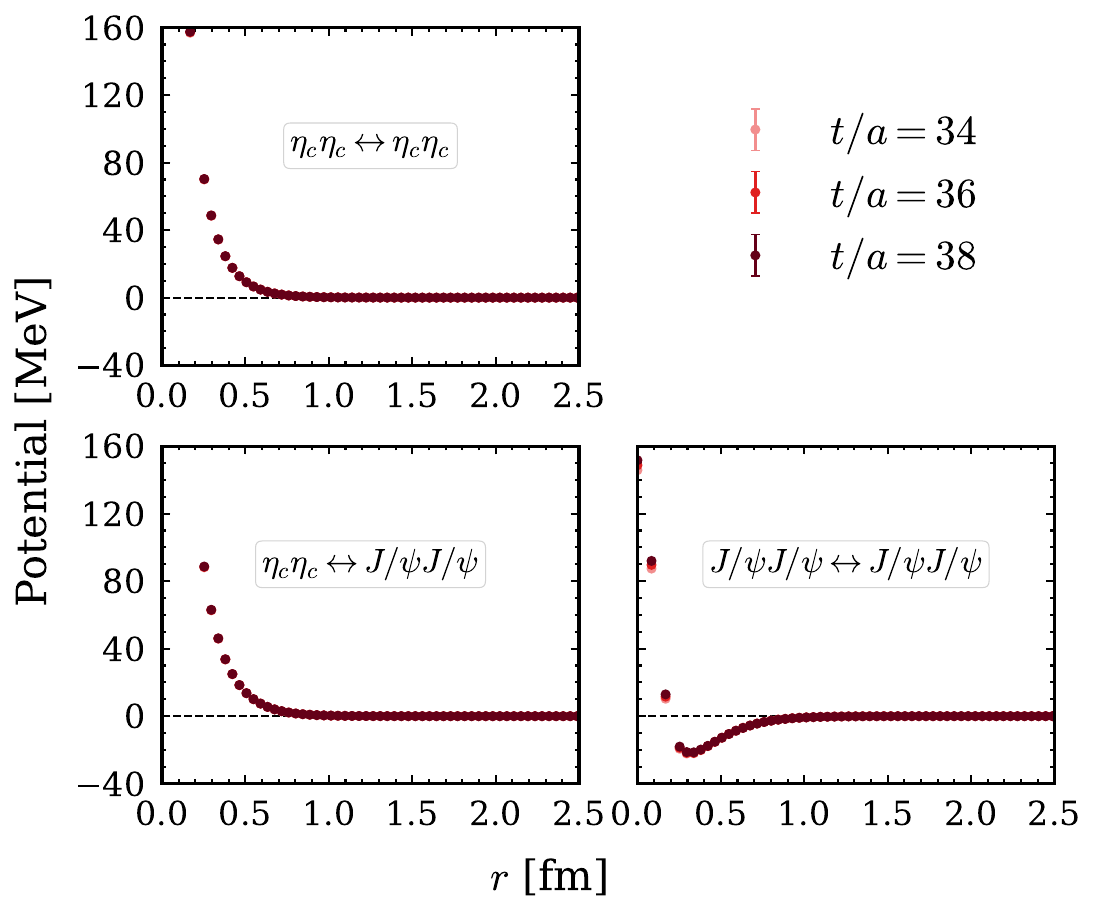}
    \caption{The coupled $2\eta_c$--$2J/\psi$ potentials $\tilde V_{\alpha\beta}(\vec r)$ in $S$ wave with total spin $J=0$. 
    }
    \label{Fig_til_U_diag}
\end{figure}

{\it Potentials.}--
With the lattice calculation of the $R$ correlator in Eq.~(\ref{Eq_R}), the LO potential $V$ is determined and further symmetrized as $\tilde V=(V+V^T)/2$ to enforce Hermiticity~
\footnote{For the potentials studied here, this symmetrization closely reproduces the results of Hermitianization by a similarity transformation, which preserves the eigenvalues and scattering observables of the original Hamiltonian.}. 
Shown in Fig.~\ref{Fig_til_U_diag} are the coupled $2\eta_c$--$2J/\psi$ potentials $\tilde V_{\alpha\beta}(\vec r)$ in the $S$ wave with total spin $J=0$, extracted at Euclidean times $t/a=34$, $36$, and $38$. 
The potentials extracted at different Euclidean times show only small variations, suggesting limited systematic uncertainties from inelastic-state contamination and/or higher-order terms in the derivative expansion. 
The interactions have a characteristic range of about $1$--$2$ fm, which is well contained within the lattice size of $8.1$ fm. 
The $2J/\psi$ diagonal potential features an attractive pocket accompanied by a repulsive core, whereas the $2\eta_c$ diagonal potential is repulsive over the entire range. 
The two channels are coupled through a transition potential.

\begin{figure}[htbp]
    \centering
    \includegraphics[width=1.0\linewidth]{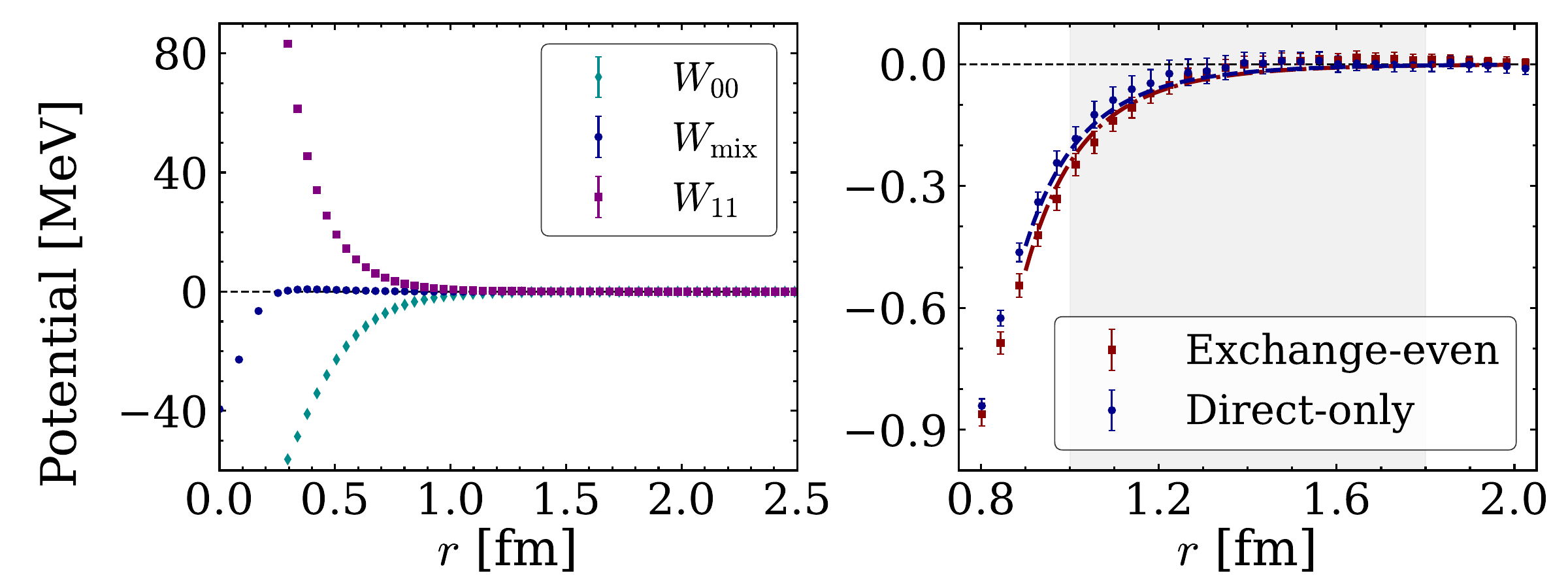}
    \caption{(Left) Coupled-channel potentials in the heavy-spin basis $|s_{2Q},s_{2\bar Q}\rangle$ defined in Eq.~(\ref{Eq_W_mtx}). (Right) Effective ``gluon-mediated" TPE
    potentials obtained by subtracting quark-exchange contributions according to Eq.~(\ref{Eq_W_even}) (red) or Eq.~(\ref{Eq_dirct_cont}) (blue). The curves show fits to the Eq.~(\ref{Eq_TPE_full}), using data in the shaded region.}
    \label{Fig_potential_analysis}
\end{figure}

To gain further insight on the coupled-channel potentials, we transform to  the heavy-spin basis $|s_{2Q},s_{2\bar Q}\rangle$, labeled by the total spin of 
the two heavy (anti)quarks, $s_{2Q} (s_{2\bar Q})$.
The particle basis and the heavy-spin basis are related by~\cite{Supp},
\begin{align}
     \begin{pmatrix}
    |2\eta_c; J=0\rangle \\
    |2J/\psi; J=0\rangle 
    \end{pmatrix} =
    \mathcal{R} 
    \begin{pmatrix}
     |0, 0\rangle \\
     |1,1 \rangle 
    \end{pmatrix}, ~~
     \mathcal{R} = 
    \begin{pmatrix}
    \frac{1}{2} & \frac{\sqrt{3}}{2} \\
    -\frac{\sqrt{3}}{2} & \frac{1}{2} 
    \end{pmatrix}.
\end{align}
The potential in the $|s_{2Q},s_{2\bar{Q}}\rangle$ basis is therefore,
\begin{align}
    \mathcal W &= \begin{pmatrix}
    W_{00} & W_{\mathrm{mix}} \\
     W_{\mathrm{mix}} & W_{11}
    \end{pmatrix} = \mathcal{R}^T\tilde{V}\mathcal{R} \nonumber\\
    &=\frac14\begin{pmatrix}
    \tilde{V}_{00}-2\sqrt{3}\tilde{V}_{01}+3\tilde{V}_{11} & \sqrt{3}(\tilde{V}_{00}-\tilde{V}_{11})-2\tilde{V}_{01} \\
    \sqrt{3}(\tilde{V}_{00}-\tilde{V}_{11})-2\tilde{V}_{01}& 3\tilde{V}_{00}+2\sqrt{3}\tilde{V}_{01}+\tilde{V}_{11}
    \end{pmatrix},\label{Eq_W_mtx}
\end{align}
which are shown in Fig.~\ref{Fig_potential_analysis} (left).
We found that $W_{00}(r)$ is attractive, whereas $W_{11}(r)$ is repulsive.
Importantly, the mixing potential $W_{\mathrm{mix}}(r)$, which induces transitions between the $|0,0\rangle$ and $|1,1\rangle$ states, is much smaller in magnitude than $W_{00}(r)$ and $W_{11}(r)$, and becomes nearly vanishing for $r\gtrsim0.3$ fm.
This observation is consistent with the approximate HQSS $SU(2)_Q\otimes SU(2)_{\bar Q}$: interactions changing the heavy-quark spin are suppressed by inverse powers of $m_Q$ and enter only at subleading order in NRQCD~\cite{Manohar:2000dt,Brambilla:2004jw}.

At the microscopic level, the interaction between two charmonia receives contributions from both quark- and gluon-mediated processes. 
Quark-exchange effects are expected to be predominantly short ranged because of the large charm-quark mass, whereas gluon-mediated interactions can generate a long-range interaction in the form of TPE potential, as discussed in Refs.~\cite{Fujii:1999xn,Brambilla:2015rqa}. 
In principle, the TPE contribution could be isolated at sufficiently large separations, where quark-exchange contributions are sufficiently suppressed. 
Since our present data are statistically distinguishable from zero only for $r\lesssim2$ fm,
we instead explore two complementary ways of subtracting the quark-exchange contributions, while keeping in mind that such a separation is not unique.

The first approach makes use of the heavy-spin structure of the interaction.
We introduce the operator decomposition,
\begin{align}
    \hat{\mathcal W}
    =
    W\hat{1}
    +W_Q\hat{\mathcal P}_Q
    +W_{\bar Q}\hat{\mathcal P}_{\bar Q}
    +W_{Q\bar Q}\hat{\mathcal P}_Q\hat{\mathcal P}_{\bar Q}, 
\end{align}
where $\hat{\mathcal P}_{Q}(\hat{\mathcal P}_{\bar{Q}})$ exchanges the spin indices of the two heavy (anti)quarks. 
These operators should  be understood as permutation operators acting in the heavy-spin space, rather than as exchanges of quarks in the microscopic wavefunction.
For the $|0,0\rangle$ and $|1,1\rangle$ states, this decomposition gives
\begin{align}
    W_{00}
    &=W- W_Q- W_{\bar Q}+W_{Q\bar Q},\\
    W_{11}
    &=W + W_Q + W_{\bar Q}+W_{Q\bar Q}. 
\end{align}
It is therefore useful to introduce the exchange-even component
\begin{align}
    W_{\mathrm{even}}(r)
    \equiv
    \frac{W_{00}(r)+W_{11}(r)}{2}
    =
    W(r)+W_{Q\bar Q}(r),\label{Eq_W_even}
\end{align}
in which the terms odd under a single $Q$- or $\bar Q$-spin permutation cancel.

As a complementary approach, we perform the subtraction directly at the level of the correlation function by retaining only the direct diagram in the  Wick contraction and excluding the quark rearrangement diagram. For the $\eta_c\eta_c$ channel, this amounts schematically to
\begin{align}
\langle \langle 2\eta_c(t)\overline{2\eta_c}(0)\rangle_F\rangle
\longrightarrow
\left\langle
\langle\eta_c(t)\overline{\eta_c}(0)\rangle_F^2
\right\rangle ,\label{Eq_dirct_cont}
\end{align}
where $\langle\cdots\rangle_F$ denotes the Wick contraction. To avoid additional complications associated with the coupled-channel system, we perform this calculation only for the (lowest) single $2\eta_c$ channel and extract a corresponding single-channel potential from the resulting $R$ correlator.

The potentials obtained from these two constructions are shown in Fig.~\ref{Fig_potential_analysis} (right). Despite their different definitions, they are consistent with each other at long distances of $r\gtrsim1.0$ fm, and both exhibit a weak attraction. 
This agreement strengthens the interpretation that the long-range interaction may correspond to a genuine TPE contribution. We therefore compare their long-range behavior with the analytic TPE expression of Ref.~\cite{Brambilla:2015rqa},
\begin{align}
V_\mathrm{TPE}(r)=&-\frac{\pi\beta^2x^2}{216r^7}[ p_1(x)K_1(2x) +p_2(x)K_2(2x)]  \label{Eq_TPE_full}
\end{align}
where $x=m_\pi r$, $p_{1,2}(x)$ are polynomials of $x$~\cite{Supp}, and $K_n(x)$ denotes the modified Bessel function of the second kind. 
A fit to data of $1.0\leq r\leq1.8$ fm gives  the chromo-polarizability $\beta = 2.3(3)~\mathrm{GeV}^{-3}$ with $\chi^2/\mathrm{d.o.f.}=1.3$ (See Refs.~\cite{Polyakov:2018aey, Castella2018, Dong:2022rwr,Zhang:2025zaa} for related determinations of $\beta$).
The consistency between the two constructions, together with their agreement with the expected TPE behavior at long distances, supports the interpretation of the observed weak attraction as a manifestation of the long-range TPE interaction.

\begin{figure}[hbpt]
    \centering
    \includegraphics[width=1.0\linewidth]{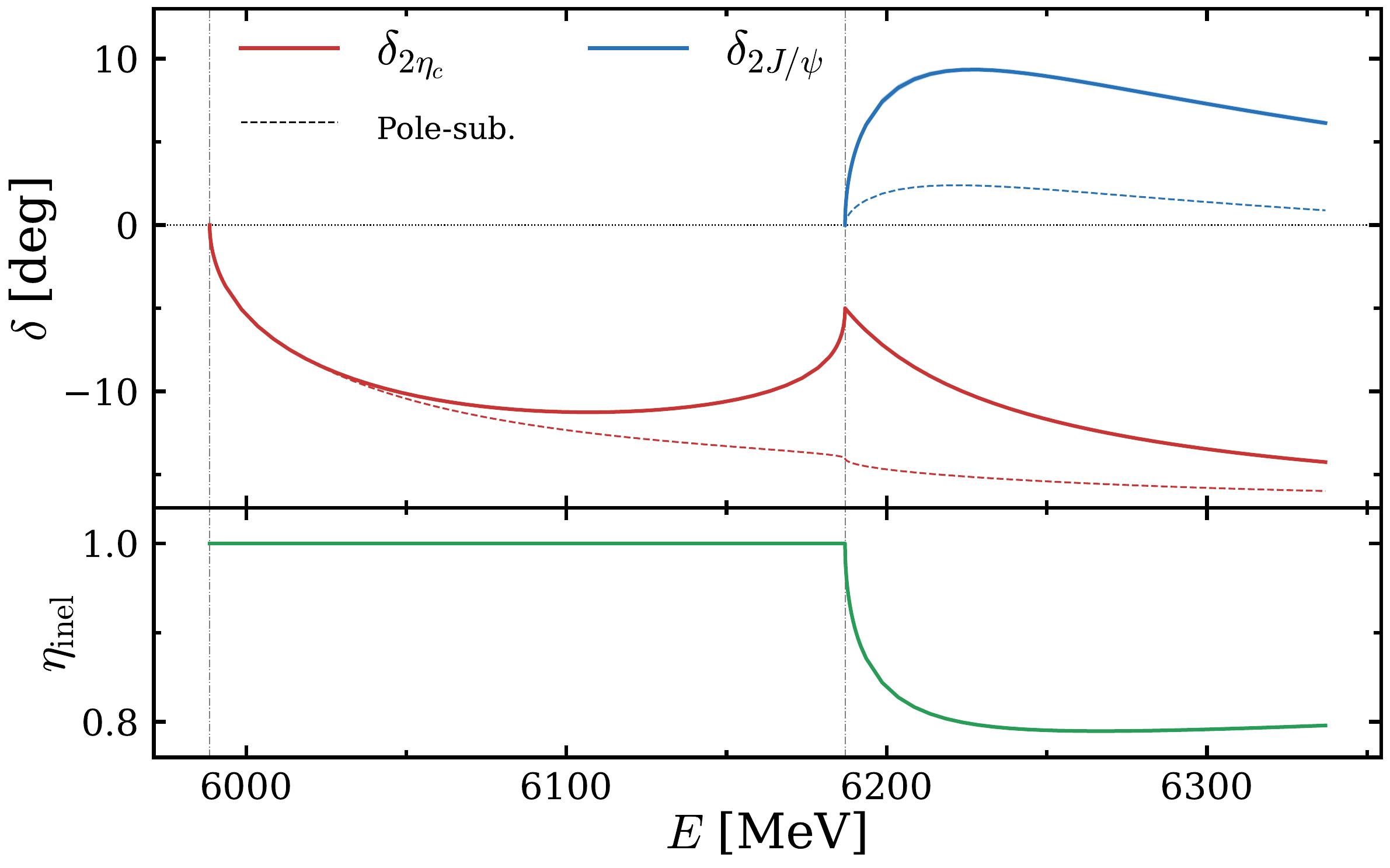}
    \caption{Scattering phase shifts $\delta_{2\eta_c}$ and $\delta_{2J/\psi}$, and inelasticity $\eta$ for coupled $2\eta_c$--$2J/\psi$ scattering.
    Solid curves show the full results, while dashed curves are obtained after the pole subtraction in Eq.~(\ref{Eq_T_sub}). The comparison illustrates the influence of the resonance pole pair.
    Two thresholds are marked by vertical dash-dotted lines.
    }
    \label{Fig_phaseshift}
\end{figure}

{\it Scattering analysis.}--
To obtain physical observables, we solve the coupled-channel Lippmann–Schwinger equation for the $T$ matrix in infinite volume. This requires constructing continuous infinite-volume potentials from discrete finite-volume lattice data. We first interpolate the lattice potentials using shape-preserving piecewise cubic Hermite interpolating polynomials~\cite{Fritsch:1980ubs}. To extend them to infinite volume, we adopt two prescriptions beyond $r=2.0$ fm, where the lattice potentials become statistically consistent with zero: either setting them to zero or extrapolating with the TPE form in Eq.~(\ref{Eq_TPE_full}), motivated by the long-range behavior discussed in the previous section. The latter also allows us to explicitly account for the nearest left-hand cut associated with TPE~\cite{Du:2023hlu,Meng:2023bmz,Raposo:2023oru,Aoki:2025jvi,Baiao-Raposo:2026uyo}.
See Supplemental material~\cite{Supp} for more details about the scattering analysis.

The $S$ matrix is constructed as
\begin{align}\label{Eq_S}
S_{\alpha\beta} & = I_{\alpha\beta}-4i(\mu_\alpha p_\alpha)^{1/2}T_{\alpha\beta} (\mu_\beta p_\beta)^{1/2}\nonumber \\
&=
\begin{pmatrix}
\eta e^{2i\delta_{2\eta_c}}  & -i\sqrt{1-\eta^2}e^{i(\delta_{2J/\psi}+\delta_{2\eta_c})} \\
-i\sqrt{1-\eta^2}e^{i(\delta_{2J/\psi}+\delta_{2\eta_c})} & \eta e^{2i\delta_{2J/\psi}}
\end{pmatrix},
\end{align}
where $\delta_{2\eta_c}$ and $\delta_{2J/\psi}$ are the phase shifts in the Stapp (bar-phase) convention,
and $\eta$ is the inelasticity. Figure~\ref{Fig_phaseshift} shows these quantities as functions of the total energy, $E=2\sqrt{m^2_\alpha + p^2_\alpha}$.
Near the $2\eta_c$ threshold, $\delta_{2\eta_c}$ decreases smoothly from zero, characteristic of a repulsive interaction. 
As the energy approaches and crosses the $2J/\psi$ threshold, $\delta_{2\eta_c}$ develops a pronounced peak, while $\delta_{2J/\psi}$ exhibits an enhancement. 
At the same time, channel mixing drives the inelasticity $\eta$ away from unity.

Near each threshold, the phase shift can be described by the effective-range expansion,
$f^{-1}_{\alpha\alpha} =-\frac{1}{a_0}+\frac{1}{2}r_\mathrm{eff}p_\alpha^2+\mathcal{O}(p^4_\alpha) -ip_\alpha$ with $f_{\alpha\alpha}=-2\mu_\alpha T_{\alpha\alpha}$.
From the phase shifts in Fig.~\ref{Fig_phaseshift}, we obtain,
\begin{align}
    & a^{2\eta_c}_0=0.106(1)\left(^{+0}_{-1}\right) \mathrm{fm}, \\
    & r^{2\eta_c}_\mathrm{eff}=-1.3(1)\left(^{+1}_{-0}\right) \mathrm{fm}, \\
    & a^{2J/\psi}_0=-0.162(7)\left(^{+0}_{-6}\right)- i\Big(0.107(1)\left(^{+1}_{-0}\right)\Big)\mathrm{fm}, \\
    & r^{2J/\psi}_\mathrm{eff}=1.8(1)\left(^{+1}_{-0}\right) -i\Big(1.2(2)\left(^{+1}_{-0}\right)\Big)\mathrm{fm} .
\end{align} 
Here the central values together with the statistical uncertainty shown in the first parentheses are obtained from the potentials at $t/a=36$ with zero tail.
The systematic uncertainties in the second parentheses are
estimated by varying the Euclidean time $t/a$ and by comparing to the results from the potentials with TPE tail.
With only one lattice spacing, discretization effects await future study. A model estimate shows that even setting the potentials to zero at $r<a$ changes $a_0$($r_\mathrm{eff}$) by only $\sim1(3)\%$.

\begin{figure}[hbpt]
    \centering
    \includegraphics[width=1\linewidth]{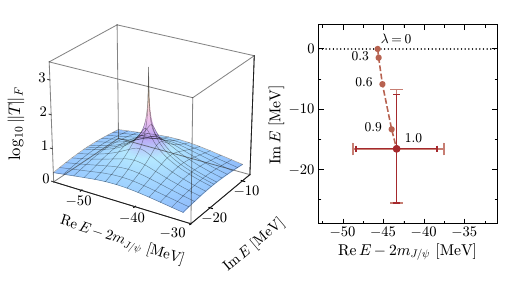}
    \caption{(Left) The $T$ matrix on the Riemann sheet characterized by $(\mathrm{Im}p_0,\mathrm{Im}p_1)=(+,-)$. (Right) The pole position and its trajectory as the transition potential is reduced as $\lambda\tilde V_{01}$ from $\lambda=1$ to $0$. Only one of the two complex-conjugate poles is shown.
    }
    \label{Fig_pole}
\end{figure}

A pronounced peak or enhancement near a threshold may signal the presence of nearby poles~\cite{Yamada:2022xam,Yamada:2023wqp,Dong:2020hxe}.
We therefore analytically continue the $T$ matrix into the complex-energy plane and identify a pair of complex-conjugate resonance poles on the  Riemann sheet characterized by $(\mathrm{Im}p_0,\mathrm{Im}p_1)=(+,-)$,
one of which is shown in Fig.~\ref{Fig_pole} (left). Their positions are,
\begin{align}
    E_\mathrm{pole}-2m_{J/\psi} = -43(5)\left(^{+3}_{-2}\right)\pm i\Big(17(9)\left(^{+0}_{-4}\right)\Big)\mathrm{MeV}.
\end{align}

To clarify the origin of the pole pair and the role of channel coupling, we scale the transition potential as $\tilde V_{01}\rightarrow\lambda\tilde V_{01}$, varying $\lambda$ from $1$ to $0$. 
As shown in Fig.~\ref{Fig_pole} (right), the real part of the pole positions changes only mildly, while the magnitude of their imaginary parts decreases rapidly.
In the decoupled limit $\lambda\to0$, 
the pole pair approaches the real axis and reduces to a single virtual-state pole
in the $2J/\psi$ channel.
This indicates that the resonance pole pair is of the quasivirtual type, which originates primarily from the moderate attraction in the $2J/\psi$ channel, with the coupling to the lower $2\eta_c$ channel generating a nonzero width. 
Previous single-channel studies~\cite{Li:2025ftn,Li:2025vbd} hint at the possibility of a virtual state in this channel.
While channel coupling was argued to be weak in these studies, our analysis reveals a sizable transition potential, as expected from HQSS, that drives the pole pair away from the real axis.

To examine the impact of the predicted pole pair on physical scattering observables, we perform the pole subtraction~\cite{Supp}
\begin{align}
    &T_\mathrm{sub}(z)=T(z)-T_\mathrm{pole}(z), \label{Eq_T_sub}\\
    &T_\mathrm{pole}(z)=\frac{R_p}{z-z_p}-\frac{R_p^*}{z+z_p^*}.
\end{align}
Here, $z(E)=\frac{\sqrt{E^2-(2m_0)^2}+\sqrt{E^2-(2m_1)^2}}{\sqrt{(2m_1)^2-(2m_0)^2}}$ is a uniformization variable that makes $T(z)$ single-valued~\cite{Kato:1965iee,Yamada:2022xam} ( $m_0=m_{\eta_c}$, $m_1=m_{J/\psi}$).
On the complex $z$ plane, 
the pole pair has positions $z_p$ and $-z^*_p$, and residues $R_p$ and $-R_p^*$, respectively.
Substituting $T_\mathrm{sub}$ into Eq.~(\ref{Eq_S}) yields the dashed curves in Fig.~\ref{Fig_phaseshift}, where the near-threshold structures are substantially reduced. 
This subtraction unambiguously isolates the pole pair's contribution but should not be interpreted as separating scattering with and without the poles, as such a separation generally violates unitarity.
The results demonstrate that the predicted pole pair contributes significantly to the threshold peak structure in $\delta_{2\eta_c}$ and the near-threshold enhancement in $\delta_{2J/\psi}$. Notably, all recent measurements of $2J/\psi$ spectrum~\cite{LHCb:2020bwg,ATLAS:2023bft,CMS:2023owd} find an enhancement near the $2J/\psi$ threshold, motivating further experimental studies in this region.

{\it $2J/\psi$ with total spin $J=2$.}--
Finally, we consider the $2J/\psi$ channel with total spin $J=2$,
to which the resonance-like structures observed experimentally above about $6.6$ GeV have recently been assigned~\cite{CMS:2025fpt}. 
A quantitative description of this energy region, however, requires additional channels, including $2\eta_c$ in the $D$ wave and excited-charmonium channels such as $\eta_c(2S)\eta_c$ and $\psi(2S)J/\psi$. 
We therefore restrict the present study to the vicinity of the $2J/\psi$ threshold, where the lower  $2\eta_c$ channel is kinematically suppressed, so that a single-channel treatment is adequate.

\begin{figure}
    \centering
    \includegraphics[width=1\linewidth]{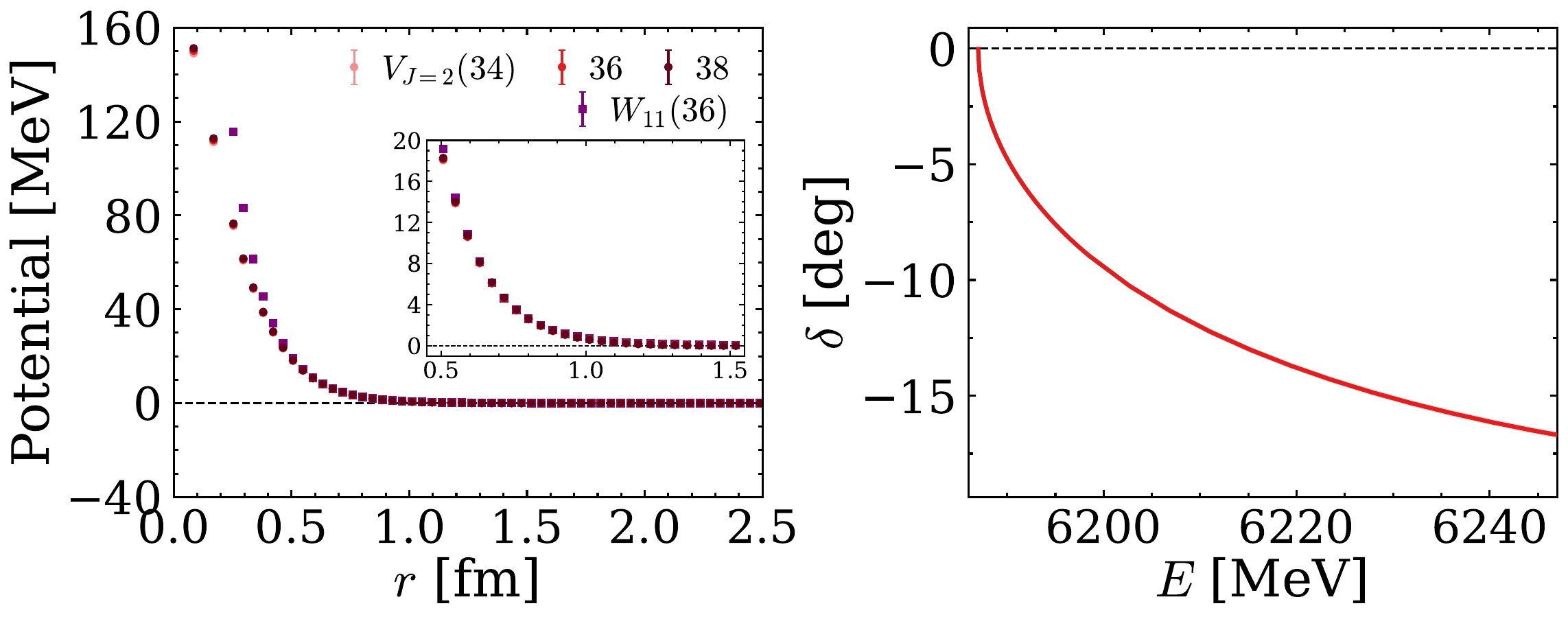}
    \caption{(Left) The $2J/\psi$ potential in $S$ wave with total spin $J=2$. The potential $W_{11}$ in heavy-spin basis defined in Eq.~(\ref{Eq_W_mtx}) is also shown for comparison. (Right) The near-threshold scattering phase shifts.}
    \label{Fig_5S2}
\end{figure}

The resulting potential is purely repulsive, as shown in Fig.~\ref{Fig_5S2} (left). In the exact HQSS and channel-decoupling limits, the $2J/\psi(J=2)$ state corresponds predominantly to the $|s_{2Q}=1,s_{2\bar Q}=1\rangle$ configuration~\cite{Supp}. 
Consequently, the potential is very similar to $W_{11}$ in Eq.~(\ref{Eq_W_mtx}), with visible differences only at short distances, $r\lesssim0.3$ fm.
The corresponding phase shift near threshold is shown in Fig.~\ref{Fig_5S2} (right), from which we obtain
\begin{align}
    a^{2J/\psi(J=2)}_0
    &=0.173(3)\left({}^{+0}_{-1}\right)\mathrm{fm},\\
    r^{2J/\psi(J=2)}_\mathrm{eff}
    &=-0.62(8)\left({}^{+7}_{-4}\right)\mathrm{fm}.
\end{align}
For comparison, the scattering length obtained from $W_{11}(r)$ is about $0.20$ fm, approximately $O(15\%)$ larger. This level of deviation is consistent with HQSS-breaking effects of order $\Lambda_{\rm QCD}/m_c$.
The repulsion in this channel together with the scattering length are consistent with those in Refs.~\cite{Li:2025ftn,Li:2025vbd, Meng:2024czd}.
We restrict our analysis to the vicinity of the $2J/\psi$ threshold, as a description at higher energies requires additional coupled channels. We note that Refs.~\cite{Li:2025ftn,Li:2025vbd} report a tensor resonance around $6.6$ GeV from a single-channel analysis.

{\it Summary.}--
We have presented a first-principles study of charmonia scattering using $(2+1)$-flavor lattice QCD at the physical point. The $S$ wave coupled $\eta_c\eta_c$--$J/\psi J/\psi$ potentials with total spin $J=0$ are extracted and analyzed in the heavy-spin basis, revealing weak mixing between different heavy-spin sectors. Subtracting quark-exchange contributions using two complementary methods unveils a weak long-range attraction consistent with two-pion exchange. The scattering analysis identifies a pair of complex-conjugate resonance poles of the quasivirtual type near the $J/\psi J/\psi$ threshold, which contributes significantly to scattering observables in this energy region. 
The near-threshold $J/\psi J/\psi$ interaction with $J=2$ is also determined and found to be approximately consistent with heavy-quark spin symmetry, with deviations compatible with the expected level of symmetry breaking.

Our results provide a first-principles foundation for understanding charmonium interactions and future phenomenological studies. 
Detailed experimental measurements of the $J/\psi J/\psi$ and/or $\eta_c\eta_c$ spectra near the $J/\psi J/\psi$ threshold would be particularly valuable for testing the predicted resonance.
Future lattice studies should incorporate higher-lying channels, and quark-annihilation and box-type contraction diagrams for a more complete understanding.

{\it Acknowledgments.}--
We acknowledge stimulating exchanges with members of the HAL QCD Collaboration.
This work was partially supported by RIKEN Incentive Research Project (``Unveiling pion-exchange interactions between hadrons from first-principles lattice QCD"), RIKEN TRIP initiative, the JSPS (Grant Nos. JP22H00129, JP22H04917, JP23H05439, and JP25K17384), and the Japan Science and Technology Agency (JST) as part of Adopting Sustainable Partnerships for Innovative Research Ecosystem (ASPIRE Grant No. JPMJAP2318). 
The lattice QCD calculations were carried out by using Fugaku supercomputers at RIKEN through HPCI System Research Project (hp240157, hp240213, hp250195, hp250224, and hp260138),  ``Program for Promoting Researches on the Supercomputer Fugaku'' (Simulation for basic science: from fundamental laws of particles to creation of nuclei) and (Simulation for basic science: approaching the new quantum era)
(Grants No. JPMXP1020200105, JPMXP1020230411)
and
MEXT Next-Generation Computational Science Global Reach \& Innovation Program ``Building a Lattice QCD Ecosystem for the GPU and AI Era" (JPMXP1920260208).
We also acknowledge support from ILDG/JLDG~\cite{ldg, Amagasa:2015zwb} and Joint Institute for Computational Fundamental Science (JICFuS).

\bibliography{references}% Produces the bibliography via BibTeX.

\end{document}

%\preprint{APS/123-QED}

\title{\textbf{Charmonia Scattering from Lattice QCD}  }% 

%========================================================================
\author{Yan Lyu}
\email{ylyu@g.ecc.u-tokyo.ac.jp}
\affiliation{RIKEN Center for Interdisciplinary Theoretical and
Mathematical Sciences (iTHEMS), RIKEN, Wako 351-0198, Japan}
\affiliation{Graduate School of Science, The University of Tokyo, Bunkyo-ku, Tokyo 113-0033, Japan}

\author{Sinya Aoki}
\email{saoki@yukawa.kyoto-u.ac.jp}
\affiliation{Fundamental Quantum Science Program (FQSP), TRIP Headquarters, RIKEN, Wako 351-0198, Japan}
\affiliation{Center for Gravitational Physics and Quantum Information, Yukawa Institute for Theoretical Physics, Kyoto University, Kyoto 606-8502, Japan}

\author{Takumi Doi}
\email{doi@ribf.riken.jp}
\affiliation{RIKEN Center for Interdisciplinary Theoretical and
Mathematical Sciences (iTHEMS), RIKEN, Wako 351-0198, Japan}

\author{Tetsuo Hatsuda}
\email{thatsuda@riken.jp}
\affiliation{RIKEN Center for Interdisciplinary Theoretical and
Mathematical Sciences (iTHEMS), RIKEN, Wako 351-0198, Japan}
\affiliation{Kavli Institute for the Physics and Mathematics of the Universe (Kavli IPMU), WPI, The University of Tokyo, Kashiwa, Chiba 277-8568, Japan}

\author{Wren Yamada}
\email{rento.yamada@riken.jp}
\affiliation{RIKEN Center for Interdisciplinary Theoretical and
Mathematical Sciences (iTHEMS), RIKEN, Wako 351-0198, Japan}
%========================================================

\date{\today}% It is always \today, today,
             %  but any date may be explicitly specified

%\keywords{Suggested keywords}%Use showkeys class option if keyword
                              %display desired
\maketitle

%\tableofcontents
\onecolumngrid
%\newpage
\renewcommand{\thefigure}{S\arabic{figure}}
\renewcommand{\theequation}{S\arabic{equation}}
\renewcommand{\thetable}{S\arabic{table}}
\setcounter{figure}{0}
\setcounter{equation}{0}
\setcounter{table}{0}

\setcounter{secnumdepth}{3}

\begin{center}
\fontsize{12pt}{15pt}{\bf{SUPPLEMENTAL MATERIAL}}
\end{center}

In this Supplemental Material, we provide additional details on the lattice calculations and scattering analysis. Section~\ref{Sec_2pt} presents the single-charmonium two-point correlation functions and the interpolation to the physical charm-quark mass. Section~\ref{Sec_basis} derives the rotation matrix connecting the particle basis to the heavy-spin basis. Section~\ref{Sec_scattering} describes the scattering analysis in detail, including the potential matrix elements, the treatment of the left-hand cut, and the pole subtraction procedure.

\section{Two-point functions of single meson}\label{Sec_2pt}
\begin{figure}[htbp]
    \centering
    \includegraphics[width=0.5\linewidth]{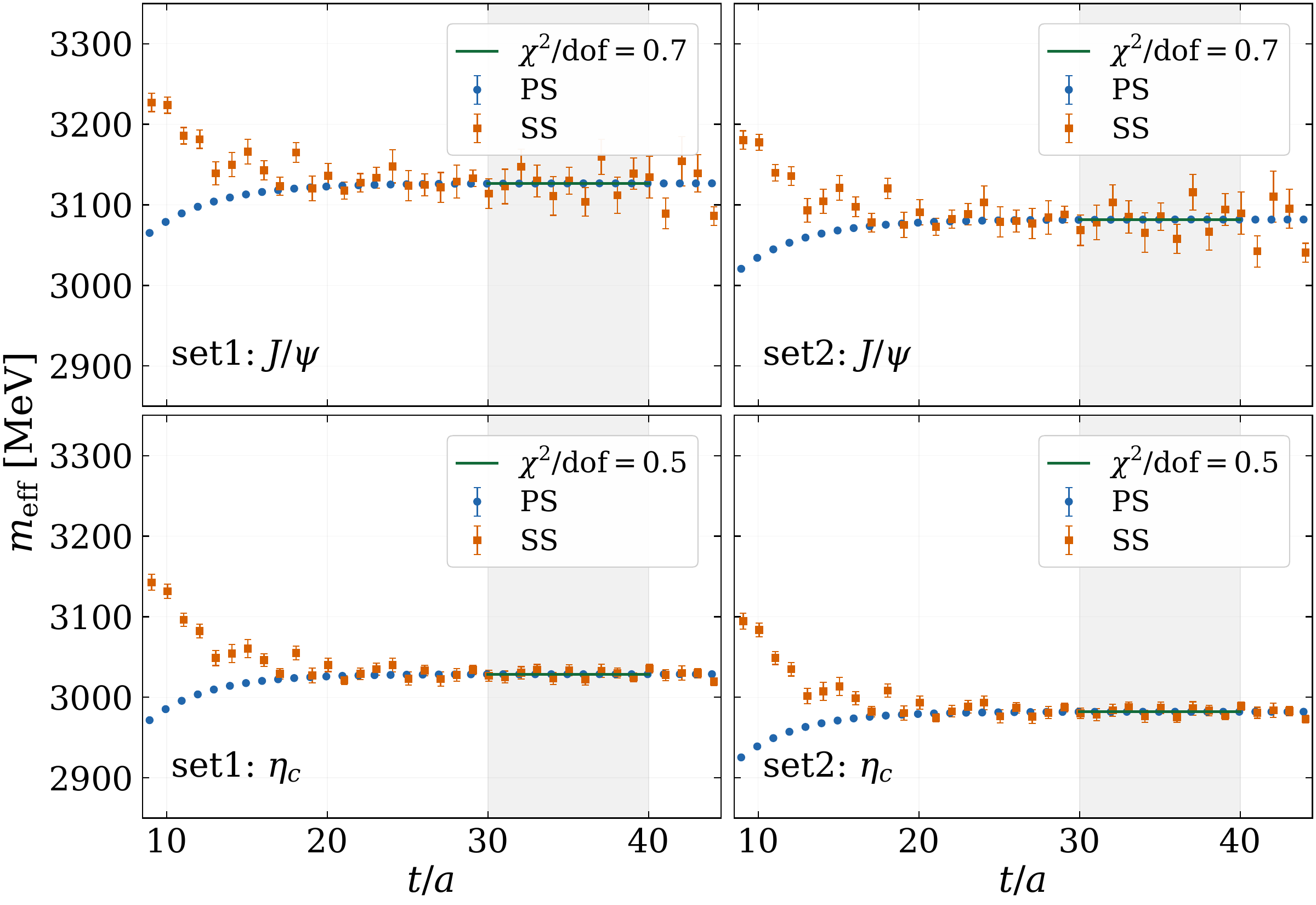}
    \caption{The effective masses of $J/\psi$ and $\eta_c$ from Set 1 and Set 2. Results from single-state fits to correlation functions of $30<t/a<40$ are shown in Table~\ref{Tab_2pt_mass}.    }
    \label{Fig_2pt_mass}
\end{figure}

We compute two types of two-point correlation functions, using either a point operator $\phi_\alpha$ or a wall-smeared operator $\Phi_\alpha$ at the sink, while employing a wall-smeared operator $\bar{\Phi}_\alpha$ at the source in both cases. 
The point-operator is defined as $i\bar c(x)\Gamma c(x)$ with $\Gamma=\gamma_i (\gamma_5)$ for $J/\psi(\eta_c)$, while the wall-smeared operator is obtained by replacing $c(x)$ with $C(t)=\frac{1}{V}\sum_{\vec x}c(\vec x, t)$
with the Coulomb gauge fixing.
The resulting correlators are fitted using a single-state ansatz to extract the mass $m_\alpha$ and the wavefunction renormalization factors:
\begin{align}
    C_\mathrm{PS}(t)
    &=\sum_{\vec x}\langle \phi_\alpha(\vec x,t)\bar{\Phi}_\alpha(0)\rangle
    =\frac{(Z_\alpha\mathcal{Z}_\alpha)^{1/2}}{2m_\alpha}e^{-m_\alpha t}
    +O(e^{-m_\alpha^*t}), \\
    C_\mathrm{SS}(t)
    &=\sum_{\vec x}\langle \Phi_\alpha(t)\bar{\Phi}_\alpha(0)\rangle
    =\frac{\mathcal{Z}_\alpha}{2m_\alpha}e^{-m_\alpha t}
    +O(e^{-m_\alpha^*t}).
\end{align}
Here, the wavefunction renormalization factors\footnote{For $J/\psi$, we use the correlator summed over the three vector indices, $\sum_{i=1}^3\langle J/\psi_i(t)J/\psi_i(0)\rangle$, rather than the averaged correlator, $\frac{1}{3}\sum_{i=1}^3\langle J/\psi_i(t)J/\psi_i(0)\rangle$. Consequently, the corresponding wavefunction renormalization factor is three times larger than that extracted from the averaged correlator.} are defined by $Z_\alpha^{1/2}=\langle 0|\phi_\alpha(\vec 0,0)|\vec p=0\rangle$ and $\mathcal{Z}_\alpha^{1/2}=\langle 0|\Phi_\alpha(0)|\vec p=0\rangle$, where $\alpha=0$ and $1$ correspond to $\eta_c$ and $J/\psi$, respectively. The results are summarized in Table~\ref{Tab_2pt_mass} and Fig.~\ref{Fig_2pt_mass}.

\begin{table}[htbp]
\centering
\caption{Charmonium masses in MeV. The $1S$ averaged mass is defined as $m_{\mathrm{avg}}=\frac14(3m_{J/\psi}+m_{\eta_c})$. A linear interpolation between the results from two sets of RHQ parameters, 
26.3\% Set 1 + 73.7\% Set 2, reproduces the experimental value of $m_{\mathrm{avg}}$~\cite{ParticleDataGroup:2026mpi}. The renormalization factor are alson shown in lattice unit for completeness.}
\label{Tab_2pt_mass}
\begin{ruledtabular}
\begin{tabular}{llllllll}
 & $m_{J/\psi}$ & $m_{\eta_c}$ & $m_{\mathrm{avg}}$ & $Z_{J/\psi}$ & $\mathcal{Z}_{J/\psi}\times10^6$ & $Z_{\eta_c}$  & $\mathcal{Z}_{\eta_c}\times 10^6$\\
\hline
Set 1 & 3126.5(1) & 3028.7(1) & 3102.1 & 1.52(3) & 1.26(2) & 0.862(6) & 0.332(2)\\
Set 2 & 3081.6(1) & 2982.0(1) & 3056.8 & 1.47(3) & 1.27(2) & 0.842(6) & 0.333(2)\\
Interpolation
      & 3093.5(1) & 2994.3(1) & 3068.7 \\
Experiment  & 3096.9 & 2984.1 & 3068.7 \\
\end{tabular}
\end{ruledtabular}
\end{table}

\section{Basis transformation}\label{Sec_basis}
Here, we derive the transformation matrix between the particle basis and the heavy-spin basis. We label the four constituent spins as $s_1$, $\bar{s}_1$, $s_2$, and $\bar{s}_2$. In the particle basis, the quark and antiquark spins within each charmonium are coupled as $\vec S_1=\vec s_1+\vec{\bar{s}}_1$ and $\vec S_2=\vec s_2+\vec{\bar{s}}_2$. In contrast, the heavy-spin basis couples the two quark spins and the two antiquark spins separately, $\vec s_{2Q}=\vec s_1+\vec s_2$ and $\vec s_{2\bar Q}=\vec{\bar{s}}_1+\vec{\bar{s}}_2$. The transformation matrix between these two coupling schemes is given by the Wigner $9j$ symbol,
\begin{align}
    R&= {}_\mathrm{P}\langle S_1S_2;J|s_{2Q}s_{2\bar Q};J\rangle_\mathrm{HQ} \nonumber\\
    &=\sqrt{(2S_1+1)(2S_2+1)(2s_{2Q}+1)(2s_{2\bar Q}+1)}
    \left\{
    \begin{array}{ccc}
        1/2 & 1/2 & S_1 \\
        1/2 & 1/2 & S_2 \\
        s_{2Q} & s_{2\bar Q} & J
    \end{array}
    \right\}.
\end{align}

For $J=0$, the spin coupling requires $S_1=S_2$ and $s_{2Q}=s_{2\bar Q}$, which reduces the transformation to a $2\times2$ matrix. The nonvanishing matrix elements are
\begin{align}
    &_\mathrm{P}\langle 00;0|00;0\rangle_\mathrm{HQ}=\frac{1}{2}, \qquad
    _\mathrm{P}\langle 00;0|11;0\rangle_\mathrm{HQ}=\frac{\sqrt{3}}{2}, \\
    &_\mathrm{P}\langle 11;0|00;0\rangle_\mathrm{HQ}=\frac{\sqrt{3}}{2}, \qquad
    _\mathrm{P}\langle 11;0|11;0\rangle_\mathrm{HQ}=-\frac{1}{2}, \label{Eq_S_R}
\end{align}
where the quantum numbers on the left and right of each inner product refer to the particle and heavy-spin bases, respectively. Thus, with the particle basis ordered as $( |00\rangle_\mathrm{P}, |11\rangle_\mathrm{P})$ and the heavy-spin basis as $(|00\rangle_\mathrm{HQ}, |11\rangle_\mathrm{HQ})$, the transformation matrix reads
\begin{align}
    R_{J=0}=
    \begin{pmatrix}
        1/2 & \sqrt{3}/2 \\
        \sqrt{3}/2 & -1/2
    \end{pmatrix}.
\end{align}
The signs of the matrix elements depend on the phase convention adopted for the basis states.
For instance, the redefinition $|S_1=1,S_2=1;J=0\rangle_\mathrm{P}\to-|S_1=1,S_2=1;J=0\rangle_\mathrm{P}$ reverses the signs of the corresponding row of $R_{J=0}$, which corresponds to Eq.~(4) in the main text.

For $J=2$, only the spin-triplet configurations contribute in both bases, yielding
\begin{align}
    _\mathrm{P}\langle S_1=1,S_2=1;J=2|s_{2Q}=1,s_{2\bar Q}=1;J=2\rangle_\mathrm{HQ}=1.
\end{align}

 \section{Details on scattering analysis}\label{Sec_scattering}
\subsection{Lippmann-Schwinger equation}
The scattering analysis is performed by solving the following coupled-channel Lippmann-Schwinger equation,
\begin{align}
     &T_{\alpha\beta}(p,p';E)=V_{\alpha\beta}(p,p')  + \sum_{\gamma}\int\frac{2q^2dq}{\pi}V_{\alpha\gamma}(p,q)G_\gamma(q;E)T_{\gamma\beta}(q,p';E),\label{Eq_LS} \\
     & G_\alpha(p;E)=\left(E-2m_\alpha -\frac{p^2}{m_{\alpha}} + i\epsilon\right)^{-1}.
\end{align}
where the momentum-space potential is obtained from $V_{\alpha\beta}(p,p')=\langle p| \tilde V_{\alpha\beta}|p'\rangle$.
Since the obtained potentials are finite and regular at short ranges,
the momentum-space kernel is sufficiently ultraviolet convergent, and no additional momentum cutoff is required in solving Eq.~(\ref{Eq_LS}).

\subsection{Potential matrix element}

To evaluate the momentum-space potential matrix elements, we construct continuous infinite-volume potentials from the discrete finite-volume lattice data. The interpolation is performed using piecewise cubic Hermite interpolating polynomials (PCHIP)~\cite{Fritsch:1980ubs}, which preserve the monotonicity and shape of the original data. Specifically, on each interval $[r_i,r_{i+1}]$, the potential is interpolated using the values $V_i$, $V_{i+1}$ and slopes $d_i$, $d_{i+1}$ as
\begin{align}
    V_\mathrm{PCHIP}(r) =
    V_i(2t^3-3t^2+1)
    +h_i d_i(t^3-2t^2+t)+V_{i+1}(-2t^3+3t^2)
    +h_i d_{i+1}(t^3-t^2),
\end{align}
where $t=(r-r_i)/h_i$ and $h_i=r_{i+1}-r_i$.

To extend the potentials beyond $R=2$ fm, where the lattice data are consistent with zero within statistical uncertainties, we consider two prescriptions: a vanishing tail and a two-pion-exchange (TPE) tail,
\begin{align}
    V^\mathrm{zero}_\mathrm{con.inf.}(r)
    &=
    \begin{cases}
        V_\mathrm{PCHIP}(r), & r<R,\\
        0, & r\geq R,
    \end{cases}\\
    V^\mathrm{TPE}_\mathrm{con.inf.}(r)
    &=
    \begin{cases}
        V_\mathrm{PCHIP}(r), & r<R,\\
        V_\mathrm{TPE}(r), & r\geq R.
    \end{cases}
\end{align}
The TPE potential is given by~\cite{Brambilla:2015rqa}
\begin{align}
V_\mathrm{TPE}(r) = -\frac{\pi\beta^2x^2}{216r^7}
\Bigl\{&
\Bigl[4(\kappa_2+3)^2 x^3
+ (3\kappa_1^2+43\kappa_2^2+14\kappa_1\kappa_2)x\Bigr]
K_1(2x) \nonumber\\
+ &2\Bigl[2(\kappa_2+3)(\kappa_1+5\kappa_2)x^2
+ (3\kappa_1^2+43\kappa_2^2+14\kappa_1\kappa_2)\Bigr]
K_2(2x)
\Bigr\},
\label{Eq_TPE_full_detail}
\end{align}
where $x=m_\pi r$, $\kappa_1=2-\frac92\kappa$, and $\kappa_2=2+\frac32\kappa$, with $\kappa=0.186$, and $K_n$ denotes the modified Bessel function of the second kind. For the chromopolarizability, we use the value $\beta=2.3~\mathrm{GeV}^{-3}$
obtained from the fit to the long-range potential in the main text.

The TPE tail contributes only to the diagonal $J/\psi J/\psi$ and $\eta_c\eta_c$ potentials, since the two-pion interaction preserves the spin of each charmonium and therefore does not induce transitions between these channels.

\subsection{Left-hand cut}
The TPE potential 
in Eq.~(\ref{Eq_TPE_full_detail})
can be expressed in terms of a spectral integral as
\begin{align}
    V_\mathrm{TPE}(r)
    &=\int_{2m_\pi}^\infty d\mu\,\rho(\mu)\frac{e^{-\mu r}}{r},\\
    \rho(\mu)
    &=-\frac{\pi\beta^2\mu}{432}\sqrt{t}
    \left[H(\mu)^2-2\kappa H(\mu)\mu^2t
    +\frac95\kappa^2\mu^4t^2\right],
\end{align}
where $t=1-4m_\pi^2/\mu^2$ and $H(\mu)=\kappa_2\mu^2+\frac23(1+\kappa_1)m_\pi^2$.

The corresponding momentum-space matrix element of the TPE tail ($r \geq R$)
is given by
\begin{align}
    \langle p|V_\mathrm{TPE}|p'\rangle
    =\int_{2m_\pi}^\infty d\mu\,\rho(\mu)I(p,p';\mu,R),
\end{align}
where
\begin{align}
    I(p,p';\mu,R)
    &=\int_R^\infty dr\,r^2j_0(pr)
    \frac{e^{-\mu r}}{r}j_0(p'r)=\frac{1}{4pp'}
    \left[C_{\mu,R}(p-p')-C_{\mu,R}(p+p')\right],
\end{align}
with
\begin{align}
    C_{\mu,R}(p)
    &=E_1((\mu-ip)R)+E_1((\mu+ip)R).
\end{align}
Here, $E_1(z)=\int_z^\infty dt\,e^{-t}/t$ denotes the exponential integral, which has a branch cut along the negative real axis. Consequently, the on-shell matrix element $\langle p|V_\mathrm{TPE}|p\rangle$ develops left-hand cuts along the imaginary momentum axis, extending from $p=\pm im_\pi$ to $p=\pm i\infty$. These cuts are inherited by the scattering $T$ matrix when the TPE tail is included in the potential.

\subsection{Pole subtraction}
\begin{figure}[htbp]
    \centering
    \includegraphics[width=0.5\linewidth]{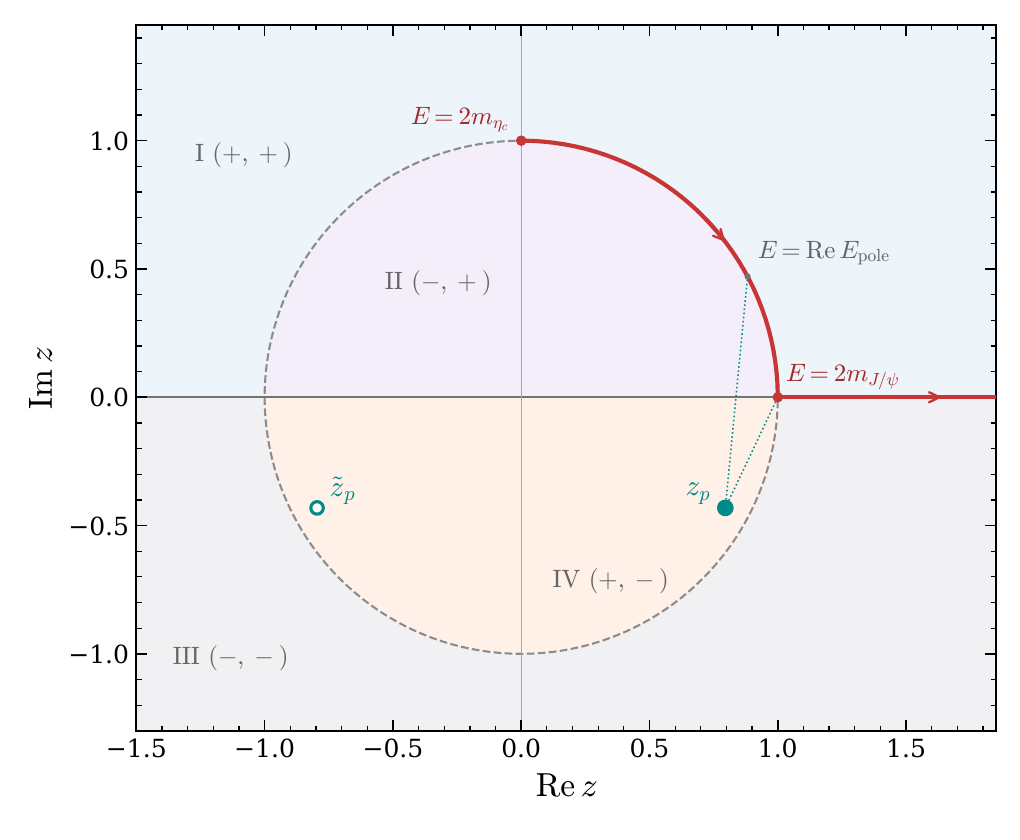}
    \caption{Complex plane of the uniformization variable $z$ defined in Eq.~(\ref{Eq_z}). The four Riemann sheets are labeled by Roman numerals, with $(\pm,\pm)$ indicating the signs of $(\mathrm{Im}\,p_0,\mathrm{Im}\,p_1)$
    with $p_0 (p_1)$ corresponding to the momentum of 
    $\eta_c(J/\psi)$.
    The red line denotes physical energies above the lower threshold, and cyan circles mark the predicted pole pair. The pole $z_p$ lies closer to the $2J/\psi$ threshold than to the region corresponding to $\mathrm{Re}\,E_\mathrm{pole}$.
    }
    \label{Fig_pole_z}
\end{figure}

To examine the impact of the predicted pole pair on physical scattering observables, we perform a pole subtraction. 
Since the pole pair lies on a different Riemann sheet from the physical one, the subtraction must account for the analytic continuation between sheets. To this end, we adopt the uniformization formalism~\cite{Kato:1965iee,Yamada:2022xam}, which makes the $T$ matrix single-valued by removing the kinematic (physical) branch points and cuts, thereby allowing a straightforward pole subtraction.
The uniformization variable $z$ is defined as,
\begin{align}
    & z=\frac{q_0 + q_1}{\Delta}, \label{Eq_z} \\
    & q_\alpha=\sqrt{E^2 -(2m_\alpha)^2}, \quad \Delta^2=(2m_1)^2-(2m_0)^2.
\end{align}
Here $q_\alpha$ is twice the channel momentum $p_\alpha=\frac12\sqrt{E^2-(2m_\alpha)^2}$ in the case of equal-mass scattering, and $m_0=m_{\eta_c}$ and $m_1=m_{J/\psi}$.
The inverse relation reads,
\begin{align}
    q_0 = \frac{\Delta}{2}\Big(z+\frac{1}{z}\Big), \quad q_1 = \frac{\Delta}{2}\Big(z-\frac{1}{z}\Big).
\end{align}
From this relation, we can properly map the four Riemann sheets of $E$ plane into different domains in the single $z$ plane, as shown in Fig.~\ref{Fig_pole_z},
where the lower(higher) threshold 
at $E = 2m_0 (2m_1)$
corresponds to $z=i(1)$, and the physical $E$ above the lower threshold is denoted by the red line.

The pole subtraction is performed as
\begin{align}
    &T_\mathrm{sub}(z)=T(z)-T_\mathrm{pole}(z), \quad
    T_\mathrm{pole}(z)=\frac{R_p}{z-z_p}+\frac{\tilde{R}_p}{z-\tilde{z}_p}.
\end{align}
On the complex $z$ plane, 
the positions and residues of the pole pair satisfy,
\begin{align}
    \tilde z_p=-z^*_p, \quad \tilde R_p=-R^*_p.
\end{align}
We choose $z_p$ as the one closer to the physical region, and compute the residue $R_p$ as following, 
\begin{align}
    R_p = R_p^E \left.\frac{dz}{dE}\right|_{E=E_\mathrm{pole}}
    =R_p^E\frac{4E_\mathrm{pole}}{\Delta^2(z_p-z_p^{-3})},
\end{align}
where $R_p^E=(2\pi i)^{-1}\oint T(E)\,dE$ is the residue in the $E$ plane, evaluated along a counterclockwise contour enclosing the pole.
The obtained $T_\mathrm{sub}(z(E))$ leads to the dashed lines in Fig. 3 in the main text.

The pole pair is shown by cyan circles in Fig.~\ref{Fig_pole_z}. The pole at $z_p$ lies closer to the $2J/\psi$ threshold than to the region corresponding to $\mathrm{Re}\,E_\mathrm{pole}$, explaining why its signature appears more significantly in the near-threshold region than around $\mathrm{Re}\,E_\mathrm{pole}$.

\bibliography{references}% Produces the bibliography via BibTeX.